\documentclass[sigconf,natbib=true,nonacm=true]{acmart}

\setcopyright{cc}
\setcctype{by-nc-sa}
\copyrightyear{2027}
\acmYear{2027}
\acmDOI{XXXXXXX.XXXXXXX}
\acmConference[SIGIR '27]{The 50th International ACM SIGIR Conference on
  Research and Development in Information Retrieval}{July 19--24, 2027}{San
  Jose, CA, USA}
\acmISBN{978-1-4503-XXXX-X/2027/07}

\usepackage{tabularx}
\usepackage{multirow}
\usepackage{colortbl}
\definecolor{oursrow}{gray}{0.92}
\usepackage{soul}
\definecolor{hlconcat}{HTML}{FAD9CB}
\definecolor{hlsteer}{HTML}{D5E5F8}
\newcommand{\hlconcat}[1]{{\sethlcolor{hlconcat}\hl{#1}}}
\newcommand{\hlsteer}[1]{{\sethlcolor{hlsteer}\hl{#1}}}
\definecolor{qrow}{gray}{0.94}
\definecolor{goldrow}{HTML}{F7ECC4}
\newcommand{\hlgold}[1]{{\sethlcolor{goldrow}\hl{#1}}}
\newlength{\goldind}
\definecolor{casesuccess}{HTML}{1A4E92}
\definecolor{casefailure}{HTML}{C0392B}
\usepackage{placeins}
\usepackage{pifont}

\newcommand{\method}{\textsc{KG-Steer}}

\begin{document}

\title{Query Expansion with Knowledge Graphs via Activation Steering in Dense Retrievers}

\author{Seungwon Ha}
\affiliation{
  \institution{Pusan National University}
  \city{Busan}
  \country{South Korea}}
\email{seungwon.ha@pusan.ac.kr}

\author{Mujeen Sung}
\authornote{Corresponding authors.}
\affiliation{
  \institution{Kyung Hee University}
  \city{Yongin}
  \country{South Korea}}
\email{mujeensung@khu.ac.kr}

\author{Donghee Choi}
\authornotemark[1]
\affiliation{
  \institution{Pusan National University}
  \city{Busan}
  \country{South Korea}}
\email{dchoi@pusan.ac.kr}

\begin{abstract}
  Query expansion helps retrieval by adding external knowledge to the query.
  Knowledge graphs (KGs) offer such knowledge as individual facts.
  However, expansion knowledge is often appended to the query.
  The appended text can dilute the original query and cause query drift, a shift away from the original intent.
  Gains are therefore unstable, and performance degrades on many queries.
  Existing KG-based query expansion methods share this problem: they condense the retrieved facts into a single passage that is appended to the query or interpolated with its embedding, and they either disturb the query or bring only small gains.
  We propose \method{}, a novel training-free method that uses activation steering to add KG knowledge to the query inside the retriever instead of in its input.
  For each query, \method{} groups retrieved triples into knowledge units and asks a large language model to score how useful each unit is for retrieval.
  \method{} then builds one steering vector per unit and adds the score-weighted sum of the vectors to the retriever's hidden representation of the query.
  On four benchmarks with four dense retrievers, \method{} achieves the best retrieval score in 12 of 16 settings and the best robustness index, which compares the numbers of improved and degraded queries, in 12.
  Appending the same knowledge as text is less effective in most settings, which shows that how the knowledge is added matters, not only what is added.
\end{abstract}



\maketitle

\section{Introduction}
\label{sec:intro}

Query expansion (QE) adds related information to a query to help a retriever find relevant documents.
QE has been studied for decades in information retrieval~\cite{carpineto2012survey}.
Classic methods select expansion terms from feedback documents, as in relevance feedback and pseudo-relevance feedback (PRF)~\cite{rocchio1971relevance,lavrenko2001relevance,abduljaleel2004rm3}, or from knowledge bases~\cite{dalton2014entity,xiong2015freebase}.
Recent methods instead ask a large language model (LLM) to write the expansion text~\cite{gao2023hyde,wang2023query2doc,jagerman2023qe,chen2024agr}.

\begin{figure}[t]
  \centering
  \includegraphics[height=0.6110\columnwidth]{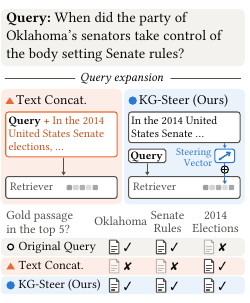}\hfill
  \includegraphics[width=0.49\columnwidth]{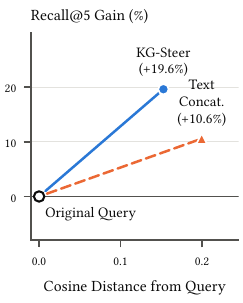}
  \Description{Two panels. Left: one MuSiQue question, abridged as "When did the party of Oklahoma's senators take control of the body setting Senate rules?", and two query expansion methods side by side. In Text Concat., the query and an appended knowledge sentence ("In the 2014 United States Senate elections, ...") enter the retriever as one text. In KG-Steer, the query enters the retriever unchanged, and the same sentence becomes a steering vector that is added to the query's hidden state inside the retriever. A table below shows which of the three gold passages (Oklahoma, Senate Rules, 2014 Elections) are in the top five: the original query retrieves Oklahoma and Senate Rules; Text Concat. retrieves only 2014 Elections; KG-Steer retrieves all three. Right: a plot over all 800 test questions of cosine distance from the original query against Recall@5 gain. Text concatenation reaches distance 0.20 and a gain of 10.6 percent; KG-Steer reaches distance 0.15 and a gain of 19.6 percent.}
  \caption{Two ways to expand a query with the same selected KG knowledge (MuSiQue, BGE-large). Left: on one question (text abridged), Text Concat.\ loses the two gold passages that the original query finds, and \method{} keeps both and finds the third. Right: over all 800 test questions, Text Concat.\ moves the query farther from the original query and gains less Recall@5.}
  \label{fig:drift}
\end{figure}

However, LLM-based expansion does not always improve retrieval.
With a dense retriever, LLM-based expansion often scores no higher than the original query and can score lower~\cite{bigdeli2026reproducibility,sun2026anchorqe}.
Retrieval also degrades when the LLM lacks knowledge about the query or when the query is ambiguous~\cite{abe2025llmqe}.
For example, Query2doc improves 19.3\% of MS MARCO queries with Qwen3-Embedding-0.6B but degrades 24.4\%~\cite{dong2026tracing}.
A long-known cause of such degradation is query drift, where the expanded query moves away from the user's original intent~\cite{mitra1998improving,venktesh2026reformir}.

Query drift has two sources.
The first source is the content of the expansion, because LLM-written text can be incorrect or may not match the corpus~\cite{lei2024csqe,abe2025llmqe}.
The second source is the way the expansion is combined with the query.
Many methods append the expansion to the query~\cite{wang2023query2doc,zhang2024mugi,xia2025kar,fang2025kirag,xu2026opqe}, so a dense retriever encodes the combined text into one embedding.
In this embedding, the appended text can dilute the query~\cite{bigdeli2026reproducibility}.
Recent studies report that retrieval performance depends strongly on how the expansion is combined with the query~\cite{jedidi2026prf,sun2026anchorqe}.
Existing methods control the influence of the expansion by repeating the query~\cite{jagerman2023qe,wang2023query2doc}, averaging embeddings~\cite{gao2023hyde,yao2025expandr}, or mixing the query and the expansion with one ratio~\cite{abduljaleel2004rm3,bui2025kgcqr,sun2026anchorqe}.
However, none of the three controls distinguishes a useful part of the expansion from a misleading part.

A knowledge graph (KG) can supply better expansion knowledge.
A KG stores knowledge as separate facts called triples~\cite{reinanda2020kg,bui2025kgcqr}, and a KG built from the retrieval corpus contains facts extracted from the corpus~\cite{bui2025kgcqr}.
Corpus-grounded facts can reduce the first source of query drift, and separate facts allow useful and misleading knowledge to be treated differently.
However, existing KG-based QE methods condense the retrieved facts into one passage and lose the second advantage~\cite{bui2025kgcqr,xia2025kar}.
The passage is then appended to the query or mixed with the query embedding, so the second source of query drift remains.

A query can also be changed inside the retriever instead of in the input text.
Activation steering adds a vector to the hidden states of a model and changes the behavior of the model, while the input stays the same~\cite{subramani2022steering,turner2023actadd,rimsky2024caa}.
\citet{dong2026tracing} show that steering a dense retriever can imitate the effect of expansion while the query text stays unchanged.
However, this approach requires training a sparse autoencoder and adds the same steering vector to every query.
A shared vector cannot carry knowledge that is specific to one query.

We propose \method{}, a novel training-free QE method that uses activation steering to add KG knowledge to the query inside the retriever.
\method{} retrieves triples for each query and groups connected triples into small sets.
Each set is the unit of scoring and steering, so we call each set a knowledge unit.
An LLM scores how useful each unit is for retrieval.
\method{} then builds one steering vector per unit and adds the score-weighted sum of the vectors to the query's hidden state at one retriever layer.
The scores give useful units more weight than misleading units, and steering leaves the query text and the document index unchanged.
Figure~\ref{fig:drift} shows text appending and \method{} on one question with the same knowledge.
Steering adds a vector to a hidden state of the retriever, so this work covers dense retrievers only.

On four benchmarks with four retrievers, \method{} achieves the best retrieval score in 12 of 16 settings (Table~\ref{tab:main}).
\method{} also achieves the best robustness index (RI), which compares the numbers of improved and degraded queries, in 12 settings (Table~\ref{tab:ri}).
Appending the same knowledge as text is less effective in most settings (Section~\ref{sec:ablation}).
We make three contributions.
\begin{itemize}
  \item We propose \method{}, a training-free QE method that adds query-specific KG knowledge to the query as steering vectors instead of as appended text.
  \item We build one steering vector per knowledge unit and weight the vectors by LLM usefulness scores, so each unit receives a separate strength.
  \item We evaluate \method{} on four benchmarks with four dense retrievers and measure robustness by counting improved and degraded queries.
\end{itemize}

\section{Related Work}
\label{sec:related}

\subsection{Query Expansion and Query Drift}
\label{sec:related-qe}
Classic QE methods protect the original query in two ways.
RM3 mixes the feedback model with the original query model~\cite{abduljaleel2004rm3}, and a constrained optimization reduces the risk of expansion~\cite{collinsthompson2009reducing}.
LLM-based methods generate the expansion text from the query alone~\cite{gao2023hyde,wang2023query2doc,mackie2023grf} or refine the generated text with corpus passages~\cite{chen2024agr,lei2024csqe}.
A second family works on embeddings.
Vector-based PRF combines the query embedding with the embeddings of top-ranked passages~\cite{li2023prf}, and ANCE-PRF trains a query encoder that reads the feedback documents~\cite{yu2021anceprf}.
TouR optimizes the query embedding at test time by gradient descent, with pseudo labels that a cross-encoder re-ranker assigns to the retrieved passages~\cite{sung2023tour}.
AnchorQE interpolates separately encoded query and expansion embeddings~\cite{sun2026anchorqe}.
ReformIR uses ranker feedback to prioritize reformulations and avoid drift~\cite{venktesh2026reformir}.
QuDAR retrieves with the query and with the expansion separately and fuses the ranked lists with weights from LLM relevance scores~\cite{kim2026qudar}.
Most of these methods add an expansion as a whole, in the input text, in the output embedding, or in the ranked list.
In contrast, \method{} adds knowledge unit by unit, as one steering vector per unit at a layer of the retriever.

\subsection{Knowledge Graphs for Retrieval}
\label{sec:related-kg}
Knowledge bases have long served as a source of expansion terms and entities~\cite{dalton2014entity,xiong2015freebase,reinanda2020kg}.
Recent work uses KGs built from the corpus in two ways.
Graph-based retrieval methods index the corpus as a graph and rank passages with graph algorithms or graph summaries~\cite{gutierrez2024hipporag,gutierrez2025hipporag2,edge2024graphrag,guo2025lightrag}, so these methods replace the retrieval pipeline.
Query-level methods keep the retriever and expand the query with a passage that an LLM writes from KG facts~\cite{bui2025kgcqr,xia2025kar}.
When an LLM judges KG facts, the LLM usually selects which triples or relations to keep~\cite{gutierrez2025hipporag2,sun2024tog,kim2023kggpt}.
In contrast, \method{} keeps the retriever and the index, scores every knowledge unit on a graded scale, and adds the units as vectors instead of text.

\subsection{Activation Steering}
\label{sec:related-steer}
Activation steering adds a vector to the hidden states of a frozen model~\cite{subramani2022steering}.
The vector is usually the difference between the activations of contrasting inputs~\cite{turner2023actadd,rimsky2024caa}.
Steering can also add knowledge to a model.
REMEDI learns a map from a sentence that states a fact to a vector~\cite{hernandez2024remedi}.
Adding the vector to the hidden representations of a language model makes the generated text consistent with the fact.
Combining several steering vectors into one vector is largely unsuccessful~\cite{vanderweij2024extending}, and other methods adjust the strength of each vector or steer only for some inputs~\cite{scalena2024multiproperty,lee2025cast}.
For dense retrievers, prior work steers with sparse autoencoder features~\cite{kang2025sparse,dong2026tracing}, uses steering to analyze bias~\cite{chen2026gender}, or adds an entity attention layer to the encoder~\cite{yamada2025kpr}.

\begin{figure*}[t]
  \centering
  \includegraphics[width=\textwidth]{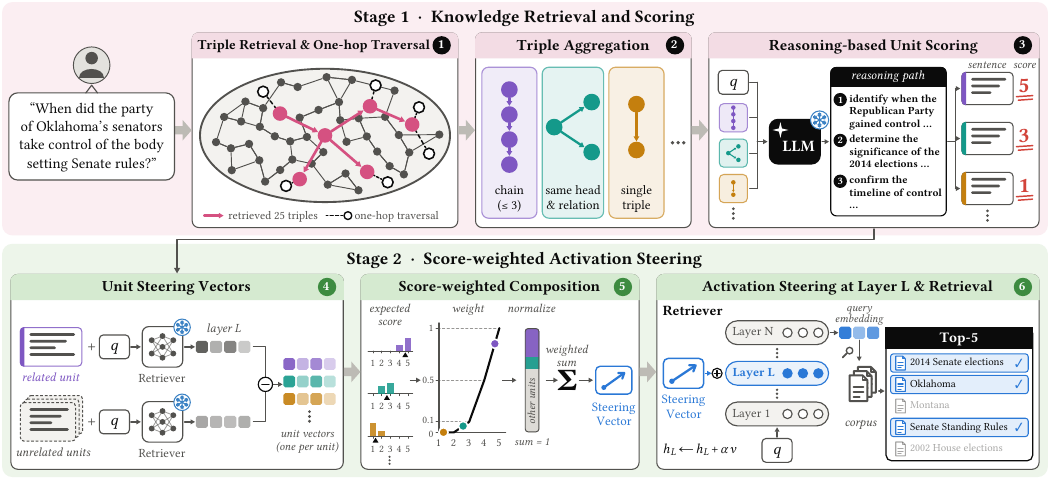}
  \Description{A two-stage pipeline diagram. Stage 1, knowledge retrieval and scoring: a user asks "When did the
  party of Oklahoma's senators take control of the body setting Senate rules?"; (1) a knowledge graph is drawn as a cloud
  of nodes in which the retrieved triples are highlighted and dashed edges show one-hop neighbors; (2) three kinds of
  knowledge units are drawn as small graphs: a chain of up to three triples, triples sharing a head and relation, and a
  single triple; (3) a frozen LLM reads the query and the units, writes a three-step reasoning path, and gives each unit a
  sentence and a score (5, 3 and 1). Stage 2, score-weighted activation steering: (4) for each unit, the retriever's
  layer-L activation for the unit sentence plus the query minus the mean activation for unrelated units plus the query
  gives a unit vector; (5) each unit's expected score over the score tokens is mapped to a weight by a curve through
  (1, 0), (2, 0), (3, 0.1), (4, 0.5) and (5, 1), the weights are normalized so that they sum to one over all units (a bar
  shows the shares of the highlighted units, with the rest labelled other units), and the weighted sum gives the steering
  vector; (6) the steering vector v, scaled by alpha, is added to the retriever's layer-L activation h_L, written as
  h_L <- h_L + alpha v, and the resulting query embedding searches the corpus. The top five passages are 2014 Senate elections, Oklahoma,
  Montana, Senate Standing Rules and 2002 House elections; the first, second and fourth are gold passages.}
  \caption{Overview of \method{} on a MuSiQue question (text abridged; values in (5) are illustrative). Stage~1 retrieves KG triples with one-hop neighbors (1), aggregates the triples into knowledge units (2), and scores each unit with an LLM (3). Stage~2 builds one steering vector per unit (4), sums the vectors with weights from the expected scores $\bar{s}_u$ (5), and adds the result $\mathbf{v}$, scaled by $\alpha$, to the hidden state $h_L$ of the query (6). Snowflakes mark frozen models, and blue rows mark gold passages.}
  \label{fig:overview}
\end{figure*}

\section{\texorpdfstring{\method{}}{KG-Steer}}
\label{sec:method}

\subsection{Preliminaries}
\label{sec:prelim}
A dense retriever encodes a query $q$ and a document $d$ into the embeddings $\mathbf{e}_q = E(q)$ and $\mathbf{e}_d = E(d)$ and ranks documents by the cosine similarity $s(q, d) = \cos(\mathbf{e}_q, \mathbf{e}_d)$.
We write $h_L(x)$ for the hidden state after layer $L$ of the token that yields the embedding, given an input text $x$.
A KG is a set of triples, each with a head entity, a relation, and a tail entity.
We build the KG from the retrieval corpus with \texttt{LLMGraphTransformer}, the general-purpose extraction tool of LangChain, using the default prompt and no restriction on entity or relation types.
The released code of KG-CQR~\cite{bui2025kgcqr} makes the same call, so KG construction is not a contribution of this paper (Section~\ref{sec:datasets}).

QE methods add an expansion text $x$ to the query by text concatenation~\cite{wang2023query2doc,chen2024agr} or by embedding interpolation with a ratio $\lambda$~\cite{gao2023hyde,li2023prf,bui2025kgcqr}.
Activation steering instead adds a vector $\mathbf{v}$ to the hidden state at layer $L$ with a steering strength $\alpha$~\cite{turner2023actadd,rimsky2024caa}.
\begin{equation}
\label{eq:forms}
\begin{aligned}
  \text{Concatenation:} \quad & \mathbf{e}_q = E(q \oplus x), \\
  \text{Interpolation:} \quad & \mathbf{e}_q = \lambda E(q) + (1 - \lambda) E(x), \\
  \text{Steering:} \quad & h_L(q) \leftarrow h_L(q) + \alpha \mathbf{v}.
\end{aligned}
\end{equation}

\subsection{Overview of \texorpdfstring{\method{}}{KG-Steer}}
\label{sec:overview}
Our proposed method, \method{}, is designed to reduce query drift when KG knowledge is added to a query.
\method{} consists of two stages, and each stage targets one source of query drift (Figure~\ref{fig:overview}).
Stage~1 targets the content of the expansion.
For each query, Stage~1 retrieves KG triples, aggregates the triples into knowledge units, and asks an LLM to score how useful each unit is for retrieval.
Stage~2 targets the way the expansion is combined with the query.
Stage~2 builds one steering vector per unit and adds the score-weighted sum of the vectors to the hidden state of the query at layer $L$.
The LLM and the retriever stay frozen, and the query text and the document index stay unchanged.

\subsection{Stage 1: Knowledge Retrieval and Scoring}
\label{sec:stage1}

\noindent\textbf{Triple Retrieval and One-hop Traversal.}
We first retrieve the 25 triples that are most similar to the query, following the retrieval step of KG-CQR~\cite{bui2025kgcqr}.
The similarity is computed between the query and the textual triplet representation (TTR) of each triple, a short LLM-written description of the triple~\cite{bui2025kgcqr}.
The retrieved triples are similar to the query text, but a multi-hop question also needs facts about an entity that the query does not name.
We therefore traverse one hop from the tail entity of each retrieved triple.
For each tail entity, we add up to five triples whose head entity is the same entity, ranked by similarity to the query.

\noindent\textbf{Triple Aggregation.}
We aggregate the collected triples into knowledge units by chaining connected triples.
Triples with the same head entity and relation form one group, and two groups are chained when the tail entity of one triple is the head entity of another triple.
A unit holds at most three triples, and each triple belongs to one unit.
A unit therefore keeps a short chain of connected facts together, so the chain is scored and added as one piece instead of as isolated triples.
Aggregation also reduces the latency of the LLM call (Section~\ref{sec:cost}).

\noindent\textbf{Reasoning-based Unit Scoring.}
Most units retrieved by similarity are not useful for the query (Section~\ref{sec:ablation}), so an LLM judges all units of a query in one call.
The LLM receives the query and the units.
The LLM first writes a reasoning path, a step-by-step account of what must be known to find the relevant documents.
For each unit $u$, the LLM then writes one sentence $t_u$ that restates the unit, a short reason, and a usefulness score $s_u$ from 1 to 5.
Scores of 5 and 4 mark units on the reasoning path, and a score of 5 marks a unit that gives the answer or a bridge entity.
A score of 3 marks relevant background outside the reasoning path, and scores of 2 and 1 mark facts unrelated to what the query asks.
Writing the reasoning path first lets each score refer to the role of the unit in the path.

\subsection{Stage 2: Score-weighted Activation Steering}
\label{sec:stage2}

\noindent\textbf{Unit Steering Vectors.}
We build one steering vector per unit from a contrast pair~\cite{rimsky2024caa}.
The positive example is the unit sentence $t_u$ prepended to the query.
The negative examples are $m = 5$ unit sentences $c_1, \dots, c_m$ of other questions, and each sentence is prepended to the same query.
The unit steering vector is the mean difference of the hidden states at layer $L$.
\begin{equation}
\label{eq:unitvec}
  \mathbf{v}_u = h_L(t_u \oplus q) - \frac{1}{m} \sum_{j=1}^{m} h_L(c_j \oplus q)
\end{equation}
The two sides of a contrast pair should differ only in the target property~\cite{turner2023actadd}.
Dense retrievers are sensitive to the form of a query even when the meaning stays the same~\cite{hagen2024queryvariation,cao2026outofstyle}.
We therefore take the negative examples from development questions whose units share no entity with the units of $q$, and we match the length of the sentences.
Every input in Eq.~\ref{eq:unitvec} is a unit sentence followed by the query, so the subtraction removes the change caused by the form of the input.
The vector $\mathbf{v}_u$ keeps the change caused by the knowledge of unit $u$.

\noindent\textbf{Score-weighted Composition.}
An integer score cannot separate two units with the same score.
We therefore use the probability-weighted sum of the scores and map the result to a weight.
\begin{equation}
\label{eq:weight}
  \bar{s}_u = \sum_{k=1}^{5} k \, p_u(k), \qquad w_u = g(\bar{s}_u)
\end{equation}
Here $p_u(k)$ is the probability of the output token $k$ at the score of unit $u$, normalized over the five scores.
The function $g$ is piecewise linear through the points $(1, 0)$, $(2, 0)$, $(3, 0.1)$, $(4, 0.5)$, and $(5, 1)$.
The points follow the score definitions of Stage~1 and were fixed on the development sets (Section~\ref{sec:hyperparams}).
Unrelated units (scores of 1 and 2) receive no weight, and background units (a score of 3) receive a small weight.
Units on the reasoning path (scores of 4 and 5) receive most of the weight.
We then combine the unit vectors into one steering vector.
\begin{equation}
\label{eq:compose}
  \mathbf{v} = r \sum_{u} \tilde{w}_u \frac{\mathbf{v}_u}{\lVert \mathbf{v}_u \rVert}
\end{equation}
Here $\tilde{w}_u = w_u / \sum_{u'} w_{u'}$ is the normalized weight and $r = \sum_{u} \tilde{w}_u \lVert \mathbf{v}_u \rVert$ is the weighted mean of the unit norms.
Each unit vector is scaled to a norm of 1 before the sum, so the contribution of each unit depends only on the weight $\tilde{w}_u$ and not on the norm.
If no unit has an integer score of at least 3, we do not steer the query and use the original query embedding.

\noindent\textbf{Activation Steering at Layer {\boldmath$L$} and Retrieval.}
At query time, the retriever encodes the query text alone.
We add $\alpha \mathbf{v}$ to the hidden state $h_L(q)$, and the layers after $L$, written $E_{>L}$, produce the steered query embedding.
\begin{equation}
\label{eq:steer}
  \tilde{\mathbf{e}}_q = E_{>L}\bigl(h_L(q) + \alpha \mathbf{v}\bigr)
\end{equation}
Documents are ranked by $\cos(\tilde{\mathbf{e}}_q, \mathbf{e}_d)$, so the document embeddings and the index stay unchanged.
When $L$ is the last layer, the steered embedding takes the same form as Interpolation (Eq.~\ref{eq:forms}).
The steered embedding is a linear combination of the output embeddings of the query, of each unit sentence with the query, and of the negative examples with the query, where the negative examples have negative coefficients.
\method{} includes this case, since the last layer is one of the candidates for $L$.
At an earlier layer, the added vector passes through the layers after $L$, so the steered embedding is no longer a linear combination of output embeddings and differs from Interpolation.
The layer $L$ and the steering strength $\alpha$ are hyperparameters (Section~\ref{sec:hyperparams}).
Section~\ref{sec:ablation} measures the effect of one-hop traversal, unit scoring, and steering by removing each step.

\section{Experimental Setup}
\label{sec:setup}

\subsection{Datasets and Knowledge Graphs}
\label{sec:datasets}
We evaluate on four benchmarks with multi-hop or entity-centric queries (Table~\ref{tab:datasets}).
MultiHop-RAG~\cite{tang2024multihoprag} asks multi-hop questions over news articles. 2WikiMultiHopQA (2Wiki)~\cite{ho2020twowiki} and MuSiQue~\cite{trivedi2022musique} ask multi-hop questions over Wikipedia passages.
PopQA~\cite{mallen2023popqa} asks single-hop questions about less popular entities.
For 2Wiki, MuSiQue, and PopQA, we use the queries and passages released with HippoRAG~2~\cite{gutierrez2025hipporag2}.
For MultiHop-RAG, we follow KG-CQR~\cite{bui2025kgcqr}, remove the null queries, which have no gold evidence, and split the articles into 512-token chunks.
We split the queries of each benchmark into a development set and a test set with a fixed random seed, stratified by question type.

\begin{table}[t]
\caption{Number of passages, development (Dev) and test queries, and triples of the knowledge graph built from the corpus of each benchmark. The passages of MultiHop-RAG are 512-token chunks of 609 news articles.}
\label{tab:datasets}
\begin{tabularx}{\columnwidth}{l*{4}{>{\raggedleft\arraybackslash}X}}
\toprule
\textbf{Benchmark} & \textbf{Passages} & \textbf{Dev} & \textbf{Test} & \textbf{Triples} \\
\midrule
MultiHop-RAG & 5,172 & 500 & 1,755 & 51,071 \\
2Wiki & 6,119 & 201 & 799 & 34,076 \\
MuSiQue & 11,656 & 200 & 800 & 77,103 \\
PopQA & 8,676 & 200 & 800 & 64,522 \\
\bottomrule
\end{tabularx}
\end{table}

We build one KG per benchmark from the retrieval passages as described in Section~\ref{sec:prelim}.
We use GPT-4o-mini for triple extraction and TTR generation.
All KG-based methods in our experiments use the same KG.

\subsection{Retrievers and LLM}
\label{sec:retrievers}
We use four dense retrievers.
BGE-large-en-v1.5~\cite{xiao2024cpack} is an encoder that takes the embedding from the [CLS] token.
Qwen3-Embedding~\cite{zhang2025qwen3embedding} is a family of decoders that take the embedding from the last token, and we use the 0.6B, 4B, and 8B models.
\method{} reads and steers the hidden state $h_L$ at the same token.
Queries for Qwen3-Embedding start with the retrieval instruction of the model card, and all methods use the same instruction.
Triple retrieval in Stage~1 uses BGE-large for every retriever, so every retriever receives the same triples.

\begin{table*}[t]
\caption{Retrieval effectiveness on the test sets. BGE denotes bge-large-en-v1.5, and 0.6B, 4B, and 8B denote the Qwen3-Embedding models. All methods that use an LLM use GPT-4o-mini, and all KG-based methods use the same knowledge graph. The best score in each column is in bold, and the second best is underlined. $^{\dagger}$QuDAR fuses the ranked lists of BM25 and the dense retriever. $^{\ddagger}$KG Summary appends the summary written by the LLM of KG-CQR to the query as text.}
\label{tab:main}
\setlength{\tabcolsep}{2pt}
\begin{tabularx}{\textwidth}{l*{16}{>{\raggedleft\arraybackslash}X}}
\toprule
\multirow{2}{*}{\textbf{Method}} & \multicolumn{4}{c}{\textbf{MultiHop-RAG} {\scriptsize\textcolor{gray}{(MAP@10)}}} & \multicolumn{4}{c}{\textbf{2Wiki} {\scriptsize\textcolor{gray}{(Recall@5)}}} & \multicolumn{4}{c}{\textbf{MuSiQue} {\scriptsize\textcolor{gray}{(Recall@5)}}} & \multicolumn{4}{c}{\textbf{PopQA} {\scriptsize\textcolor{gray}{(Recall@5)}}} \\
\cmidrule(lr){2-5}\cmidrule(lr){6-9}\cmidrule(lr){10-13}\cmidrule(lr){14-17}
 & BGE & 0.6B & 4B & 8B & BGE & 0.6B & 4B & 8B & BGE & 0.6B & 4B & 8B & BGE & 0.6B & 4B & 8B \\
\midrule
Query only & .2278 & .2879 & .3169 & .3304 & .7206 & .6990 & .7344 & .7419 & .5564 & .5578 & .5932 & .6155 & .5356 & .5006 & .5031 & .5044 \\
\midrule
\textit{PRF} & & & & & & & & & & & & & & & & \\
Average-PRF~\cite{li2023prf} {\scriptsize\textcolor{gray}{(2023)}} & .2102 & .2636 & .2861 & .2991 & .7694 & .7184 & .7635 & .7722 & .5217 & .5283 & .5581 & .5877 & .5400 & .4975 & .4994 & .5019 \\
Rocchio-PRF~\cite{li2023prf} {\scriptsize\textcolor{gray}{(2023)}} & .2220 & .2814 & .3085 & .3226 & .7653 & .7153 & .7616 & .7757 & .5498 & .5486 & .5810 & .6092 & .5387 & .4994 & .5025 & .5044 \\
\midrule
\textit{Generative QE} & & & & & & & & & & & & & & & & \\
HyDE~\cite{gao2023hyde} {\scriptsize\textcolor{gray}{(2023)}} & .2355 & .2730 & .2958 & .3150 & .7628 & .7400 & .7591 & .7656 & .5794 & .5516 & .5983 & .6197 & .5425 & .4981 & .5262 & .5431 \\
Query2doc~\cite{wang2023query2doc} {\scriptsize\textcolor{gray}{(2023)}} & .2357 & .2959 & .3210 & .3302 & .7453 & .7484 & .7707 & .7725 & .5730 & .5857 & .6349 & .6380 & .5094 & .5269 & .5275 & .5406 \\
AGR~\cite{chen2024agr} {\scriptsize\textcolor{gray}{(2024)}} & .2503 & .2986 & .3183 & .3303 & .8288 & \underline{.8129} & .8414 & .8476 & .6109 & \underline{.6259} & \underline{.6640} & \underline{.6941} & \textbf{.7063} & \underline{.5437} & \underline{.5631} & \underline{.6050} \\
QuDAR$^{\dagger}$~\cite{kim2026qudar} {\scriptsize\textcolor{gray}{(2026)}} & \textbf{.2919} & \textbf{.3097} & .3201 & .3226 & .7315 & .7106 & .7359 & .7397 & .5136 & .5277 & .5530 & .5591 & .5194 & .4994 & .5038 & .5044 \\
SPQE~\cite{xu2026opqe} {\scriptsize\textcolor{gray}{(2026)}} & .2403 & .3004 & \underline{.3224} & \textbf{.3317} & .7697 & .7572 & .7832 & .7869 & .5935 & .5976 & .6454 & .6584 & .5375 & .5188 & .5262 & .5375 \\
AnchorQE~\cite{sun2026anchorqe} {\scriptsize\textcolor{gray}{(2027)}} & .2465 & .2936 & .3208 & .3297 & .7434 & .7171 & .7600 & .7650 & .5726 & .5832 & .6136 & .6418 & .5537 & .5000 & .5038 & .5056 \\
\midrule
\textit{KG-based} & & & & & & & & & & & & & & & & \\
KG Summary$^{\ddagger}$ & .2518 & .2709 & .2893 & .3013 & .8188 & .8060 & \underline{.8651} & \underline{.8639} & .5531 & .5768 & .6382 & .6474 & .5700 & .5156 & .5450 & .5644 \\
KG-CQR~\cite{bui2025kgcqr} {\scriptsize\textcolor{gray}{(2025)}} & .2555 & .2972 & .3193 & \underline{.3307} & .8132 & .8051 & .8605 & .8620 & .5791 & .5928 & .6430 & .6551 & .5731 & .5119 & .5400 & .5531 \\
HippoRAG 2~\cite{gutierrez2025hipporag2} {\scriptsize\textcolor{gray}{(2025)}} & .2007 & .2416 & .2521 & .2542 & \underline{.9293} & .7760 & .8360 & .8423 & \underline{.6174} & .5707 & .6132 & .6451 & .5769 & .5038 & .5144 & .5131 \\
\rowcolor{oursrow}\textbf{\method{} (Ours)} & \underline{.2625} & \underline{.3026} & \textbf{.3263} & .3285 & \textbf{.9312} & \textbf{.9102} & \textbf{.9374} & \textbf{.9440} & \textbf{.6655} & \textbf{.6352} & \textbf{.6839} & \textbf{.7094} & \underline{.6794} & \textbf{.6281} & \textbf{.6456} & \textbf{.6462} \\
\bottomrule
\end{tabularx}
\end{table*}

We use GPT-4o-mini (\texttt{gpt-4o-mini-2024-07-18}) for KG construction, for unit scoring, and for every baseline that uses an LLM.
We set the temperature to 0 for unit scoring.
We read $p_u(k)$ from the log probabilities of the output tokens at the position of each score.
The API returns the five most likely tokens, and a score outside these tokens has a probability of 0.

\subsection{Baselines}
\label{sec:baselines}
We compare \method{} with eleven methods in three groups.
The PRF methods are Average-PRF and Rocchio-PRF~\cite{li2023prf}.
The generative QE methods are HyDE~\cite{gao2023hyde}, Query2doc~\cite{wang2023query2doc}, AGR~\cite{chen2024agr}, QuDAR~\cite{kim2026qudar}, SPQE~\cite{xu2026opqe}, and AnchorQE~\cite{sun2026anchorqe}.
QuDAR is the only method whose final ranking uses BM25.
The KG-based methods are KG-CQR~\cite{bui2025kgcqr}, KG Summary, and HippoRAG~2~\cite{gutierrez2025hipporag2}.
KG Summary takes the passage that the LLM of KG-CQR writes from the retrieved triples and appends the passage to the query as text.
HippoRAG~2 ranks passages with a graph algorithm instead of expanding the query.
We use the official implementation of each method, except Query2doc, QuDAR, and AnchorQE, which we reimplemented from the papers.

\subsection{Evaluation Metrics}
\label{sec:metrics}
We report MAP@10 for MultiHop-RAG, the official metric of the benchmark~\cite{tang2024multihoprag}, and Recall@5 for the other three benchmarks, following HippoRAG~2~\cite{gutierrez2025hipporag2}.
We also report the robustness index (RI)~\cite{collinsthompson2009reducing}, which compares the numbers of improved and degraded queries.
RI is the number of improved queries minus the number of degraded queries, divided by the number of all queries.
Each query is compared with the result of the same retriever for the query alone.
For significance, we compute the 95\% bootstrap percentile confidence interval of the mean per-query difference with 2,000 resamples~\cite{efron1993bootstrap}.
A difference is significant when the interval excludes zero.

\subsection{Hyperparameters}
\label{sec:hyperparams}
We choose the layer $L$ and the steering strength $\alpha$ on the development set, separately for each benchmark and retriever.
The search covers every layer and $\alpha \in \{0.25, 0.5, 1, 1.5, 2, 3, 4, 6\}$, and we select the values with the best score on the main metric of each benchmark.
In 15 of 16 settings, the chosen layer is in the last quarter of the layers, and in 6 of these 15 the chosen layer is the last layer.
We fixed the weight function $g$ on the development sets and use the same $g$ in all 16 settings.
On the development sets, $g$ scores higher on average than equal weights and a linear mapping of the scores, and a power or an exponential mapping with the same shape as $g$ gives the same score.
We tune every baseline hyperparameter that requires tuning on the same development sets, and the other baselines use the official settings.

\section{Results and Analysis}
\label{sec:results}

\subsection{Main Results}
\label{sec:main-results}
\method{} achieves the best score in 12 of 16 settings (Table~\ref{tab:main}).
The four retrievers differ in architecture.
BGE is an encoder that takes the embedding from the [CLS] token, and Qwen3-Embedding is a decoder that takes the embedding from the last token.
\method{} improves retrieval with both architectures, so the improvement does not depend on the properties of one retriever.

\begin{table*}[t]
\caption{Robustness index (RI)~\cite{collinsthompson2009reducing} on the test sets. Each query is compared with the query alone by the metric of Table~\ref{tab:main}. Retriever abbreviations, $\dagger$, and $\ddagger$ follow Table~\ref{tab:main}. The best RI in each column is in bold, and the second best is underlined.}
\label{tab:ri}
\setlength{\tabcolsep}{2pt}
\begin{tabularx}{\textwidth}{l*{16}{>{\raggedleft\arraybackslash}X}}
\toprule
\multirow{2}{*}{\textbf{Method}} & \multicolumn{4}{c}{\textbf{MultiHop-RAG}} & \multicolumn{4}{c}{\textbf{2Wiki}} & \multicolumn{4}{c}{\textbf{MuSiQue}} & \multicolumn{4}{c}{\textbf{PopQA}} \\
\cmidrule(lr){2-5}\cmidrule(lr){6-9}\cmidrule(lr){10-13}\cmidrule(lr){14-17}
 & BGE & 0.6B & 4B & 8B & BGE & 0.6B & 4B & 8B & BGE & 0.6B & 4B & 8B & BGE & 0.6B & 4B & 8B \\
\midrule
\textit{PRF} & & & & & & & & & & & & & & & & \\
Average-PRF~\cite{li2023prf} {\scriptsize\textcolor{gray}{(2023)}} & $-$.220 & $-$.307 & $-$.353 & $-$.390 & .115 & .041 & .069 & .076 & $-$.098 & $-$.086 & $-$.091 & $-$.077 & .009 & $-$.006 & $-$.007 & $-$.005 \\
Rocchio-PRF~\cite{li2023prf} {\scriptsize\textcolor{gray}{(2023)}} & $-$.083 & $-$.172 & $-$.154 & $-$.236 & .103 & .035 & .064 & .076 & $-$.021 & $-$.026 & $-$.037 & $-$.019 & .006 & $-$.003 & $-$.001 & .000 \\
\midrule
\textit{Generative QE} & & & & & & & & & & & & & & & & \\
HyDE~\cite{gao2023hyde} {\scriptsize\textcolor{gray}{(2023)}} & .103 & $-$.094 & $-$.146 & $-$.149 & .090 & .096 & .063 & .064 & .030 & $-$.043 & $-$.013 & $-$.010 & .015 & $-$.005 & .046 & .077 \\
Query2doc~\cite{wang2023query2doc} {\scriptsize\textcolor{gray}{(2023)}} & .030 & .068 & .037 & $-$.006 & .056 & .124 & .101 & .086 & .026 & .048 & .077 & .037 & $-$.051 & .052 & .049 & .072 \\
AGR~\cite{chen2024agr} {\scriptsize\textcolor{gray}{(2024)}} & .083 & .053 & $-$.003 & $-$.020 & .213 & .227 & .213 & .213 & .110 & \underline{.129} & \underline{.135} & \underline{.170} & \textbf{.341} & \underline{.086} & \underline{.120} & \underline{.201} \\
QuDAR$^{\dagger}$~\cite{kim2026qudar} {\scriptsize\textcolor{gray}{(2026)}} & \textbf{.271} & \textbf{.112} & .028 & $-$.010 & .024 & .028 & .006 & .000 & $-$.110 & $-$.092 & $-$.101 & $-$.147 & $-$.031 & $-$.003 & .001 & .000 \\
SPQE~\cite{xu2026opqe} {\scriptsize\textcolor{gray}{(2026)}} & .066 & \underline{.099} & .054 & \textbf{.006} & .123 & .149 & .131 & .121 & .070 & .069 & .106 & .100 & .005 & .036 & .046 & .066 \\
AnchorQE~\cite{sun2026anchorqe} {\scriptsize\textcolor{gray}{(2027)}} & .128 & .095 & \underline{.066} & \underline{$-$.003} & .053 & .043 & .063 & .059 & .039 & .060 & .049 & .064 & .036 & $-$.001 & .001 & .003 \\
\midrule
\textit{KG-based} & & & & & & & & & & & & & & & & \\
KG Summary$^{\ddagger}$ & .083 & $-$.121 & $-$.207 & $-$.197 & .248 & \underline{.265} & \underline{.324} & \underline{.309} & $-$.036 & .015 & .087 & .050 & .069 & .030 & .084 & .120 \\
KG-CQR~\cite{bui2025kgcqr} {\scriptsize\textcolor{gray}{(2025)}} & .121 & .034 & $-$.015 & $-$.034 & .224 & .262 & .312 & .305 & .046 & .072 & .104 & .081 & .075 & .022 & .074 & .098 \\
HippoRAG 2~\cite{gutierrez2025hipporag2} {\scriptsize\textcolor{gray}{(2025)}} & $-$.190 & $-$.279 & $-$.320 & $-$.350 & \underline{.464} & .193 & .247 & .250 & \underline{.133} & .022 & .035 & .060 & .083 & .006 & .022 & .018 \\
\rowcolor{oursrow}\textbf{\method{} (Ours)} & \underline{.186} & .062 & \textbf{.071} & $-$.021 & \textbf{.472} & \textbf{.487} & \textbf{.459} & \textbf{.444} & \textbf{.236} & \textbf{.165} & \textbf{.190} & \textbf{.205} & \underline{.287} & \textbf{.255} & \textbf{.285} & \textbf{.284} \\
\bottomrule
\end{tabularx}
\end{table*}

The improvement comes from how KG knowledge is selected and added.
KG-CQR and KG Summary start from the same KG and the same 25 retrieved triples as \method{}, but the results diverge.
KG Summary appends the whole summary to the query as text and scores significantly below the query alone on MultiHop-RAG with the three Qwen3 retrievers.
KG-CQR keeps a share of the original query embedding, with the ratio chosen on the development set.
The score does not drop, but the rise is smaller (from 0.5006 to 0.5119 on PopQA with Qwen3-0.6B).
From the same 25 triples, \method{} reaches 0.6281.
The knowledge source is the same, so the difference arises in the two later steps, unit scoring and steering.

The gain is large when the retriever must find a passage about an entity that the query does not mention.
A PopQA question has two gold passages.
One passage is about the entity in the question, and the other passage is about the entity that answers the question.
The query alone finds only the first passage, so Recall@5 stays near 0.50.
The KG supplies the answer entity, and \method{} reaches 0.63 to 0.68 with all four retrievers.
The same pattern holds on 2Wiki and MuSiQue (Section~\ref{sec:qtype}).

The gain is smaller on MultiHop-RAG than on the other benchmarks, and three of the four settings where \method{} is not the best are on this benchmark.
With BGE, QuDAR is significantly better (0.2919 vs.\ 0.2625).
QuDAR benefits from its BM25 list, which alone scores 0.2663, above the query alone with BGE (0.2278).
QuDAR with Qwen3-0.6B and SPQE with Qwen3-8B score higher than \method{}, but the differences are not significant.
With Qwen3-8B, \method{} does not differ from the query alone (0.3285 vs.\ 0.3304), and no baseline is significantly better than the query alone in this setting.

\subsection{Robustness to Query Drift}
\label{sec:robustness}
A mean score can hide query drift.
When query drift occurs, some queries retrieve worse results after expansion.
The mean score offsets degraded queries against improved queries and does not show this loss.
KG-CQR is an example.
On MultiHop-RAG with Qwen3-4B, MAP@10 rises from 0.3169 to 0.3193, but RI is negative, so more queries degrade than improve.
We therefore examine the results per query.

\begin{figure}[t]
  \centering
  \includegraphics[width=\columnwidth]{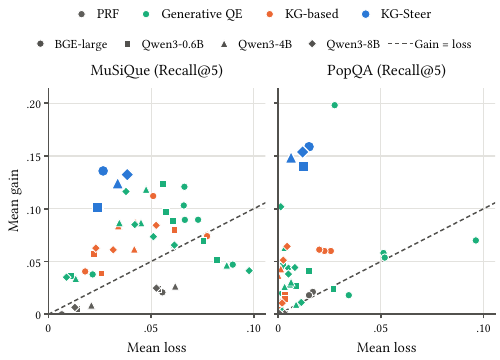}
  \Description{Two scatter plots, one per benchmark (MuSiQue, PopQA), of mean gain (y) against mean loss (x) over the test questions, relative to the query alone. Each point is one method with one retriever; colour marks the method group (PRF, generative query expansion, other KG-based methods, KG-Steer) and marker shape the retriever. A dashed diagonal marks equal gain and loss. KG-Steer has the largest mean gain in 6 of the 8 benchmark-retriever pairs shown, and no other method both gains more and loses less in 8 of them.}
  \caption{Mean gain and mean loss of each method on the test sets of MuSiQue and PopQA, with one point per retriever. For each query, the gain is the rise in Recall@5 over the query alone, and the loss is the drop. The mean loss is the downside risk of \citet{collinsthompson2009reducing}. On the dashed line, the gain equals the loss. Colors follow the method groups of Table~\ref{tab:main}, and marker shapes show the retrievers.
}
  \label{fig:riskreward}
\end{figure}

With \method{}, far more queries improve than degrade.
\method{} achieves the best RI in 12 of 16 settings (Table~\ref{tab:ri}).
On MuSiQue with BGE, 248 queries improve and 59 degrade.
Two parts of Section~\ref{sec:stage2} reduce the number of degraded queries.
A unit with a low score receives no weight, and a query without a useful unit is not steered and keeps the original result.

For existing methods, a smaller loss comes with a smaller gain.
Most baselines fall into two groups in Figure~\ref{fig:riskreward}.
Rocchio-PRF and AnchorQE give a large share to the original query, so the query moves little, and both the loss and the gain are small.
AGR and KG Summary append the whole expansion text, so the gain is large but the loss is also large.
KG-CQR belongs to either group, depending on the ratio $\lambda$.
In both groups, the useful part and the misleading part of the expansion enter with the same strength.
A lower strength also reduces the influence of the useful knowledge.
\method{} assigns a separate strength to each unit and is not bound to this trade-off.
In none of the 16 settings does a baseline gain more and lose less than \method{}.

\subsection{Ablation Study}
\label{sec:ablation}
Table~\ref{tab:ablation} removes one part of \method{} at a time on MuSiQue and PopQA.
\method{} needs unit scoring and steering in combination.
Without unit scores, steering mixes all unit vectors with equal weights, while the units and the vectors are unchanged.
On MuSiQue with BGE, the score then falls from 0.6655 to 0.5568, because most KG knowledge retrieved by similarity to the query is not useful.
On MuSiQue, only 17.8\% of the retrieved units contain a triple extracted from a gold passage.
The unit scores give 73.3\% of the weight to the units from gold passages.
This result corresponds to the first source of query drift, the content of the expansion.

\begin{table}[t]
\caption{Ablation of \method{} on the test sets of MuSiQue and PopQA. R@5 is Recall@5, and the robustness index (RI) is measured against the Query only row. Text Concat.\ appends the sentences of the units with an integer score of at least 3 to the query instead of steering. Interpolation mixes the final embeddings of the inputs $t_u \oplus q$, weighted by the same $\tilde{w}_u$, with the query embedding, with $\lambda$ chosen on the development set. Each steering variant chooses the layer and $\alpha$ on the development set. In each benchmark, the best value in each column is in bold, and the second best is underlined.
}
\label{tab:ablation}
\setlength{\tabcolsep}{3.5pt}
\begin{tabularx}{\columnwidth}{l*{4}{>{\centering\arraybackslash}X}}
\toprule
\multirow{2}{*}{\textbf{Method}} & \multicolumn{2}{c}{\textbf{BGE}} & \multicolumn{2}{c}{\textbf{Qwen3-8B}} \\
\cmidrule(lr){2-3}\cmidrule(lr){4-5}
 & R@5 & RI & R@5 & RI \\
\midrule
\multicolumn{5}{l}{\textit{MuSiQue}} \\[2pt]
Query only & .5564 & -- & .6155 & -- \\
\rowcolor{oursrow}\textbf{\method{} (Ours)} & \textbf{.6655} & \textbf{.236} & \textbf{.7094} & \textbf{.205} \\
\cmidrule(l{0.8em}){1-5}
\hspace{0.8em}w/o one-hop traversal & .6482 & .186 & .6960 & .176 \\
\hspace{0.8em}w/o unit scoring & .5568 & .003 & .6353 & .046 \\
\cmidrule(l{0.8em}){1-5}
\hspace{0.8em}Text Concat. (w/o steering) & .6152 & .105 & .6659 & .101 \\
\hspace{0.8em}Interpolation (w/o steering) & \underline{.6561} & \underline{.216} & \underline{.6965} & \underline{.179} \\
\midrule
\multicolumn{5}{l}{\textit{PopQA}} \\[2pt]
Query only & .5356 & -- & .5044 & -- \\
\rowcolor{oursrow}\textbf{\method{} (Ours)} & .6794 & .287 & \underline{.6462} & \underline{.284} \\
\cmidrule(l{0.8em}){1-5}
\hspace{0.8em}w/o one-hop traversal & \underline{.6906} & \underline{.310} & \textbf{.6587} & \textbf{.309} \\
\hspace{0.8em}w/o unit scoring & .5544 & .037 & .5356 & .062 \\
\cmidrule(l{0.8em}){1-5}
\hspace{0.8em}Text Concat. (w/o steering) & .6444 & .219 & \underline{.6462} & \underline{.284} \\
\hspace{0.8em}Interpolation (w/o steering) & \textbf{.6950} & \textbf{.319} & .5844 & .160 \\
\bottomrule
\end{tabularx}
\end{table}

The same knowledge gains less and loses more when appended as text.
Text Concat.\ appends the sentences of the same selected units to the query, so only the way of adding differs.
Over all 16 settings, \method{} is significantly better in 10 (0.6655 vs.\ 0.6152 on MuSiQue with BGE) and significantly worse in 3, all on 2Wiki (Section~\ref{sec:qtype}).
The difference in RI is larger (0.236 vs.\ 0.105).
Two reasons explain the difference.
First, appended sentences all enter with the same share.
On MuSiQue, 42.1\% of the appended sentences do not come from gold passages, and the retriever encodes these sentences together with the query.
Second, the appended text moves the query embedding farther from the original position (cosine distance 0.20 vs.\ 0.15 in Figure~\ref{fig:drift}) and still gains less.
This result corresponds to the second source, the way of combination.

With the same units and the same weights, \method{} still scores higher than Interpolation in most settings.
Interpolation mixes the final embeddings of the inputs $t_u \oplus q$ with the query embedding (Eq.~\ref{eq:forms}).
Over all 16 settings, \method{} is significantly better in 10 (0.6462 vs.\ 0.5844 on PopQA with Qwen3-8B) and on par in five.
The exception is PopQA with BGE, where \method{} is significantly worse (0.6794 vs.\ 0.6950).
In six of the 16 settings, the chosen layer is the last one, where \method{} takes the same form as Interpolation (Section~\ref{sec:stage2}).
\method{} is still significantly better in five of the six and on par in one.
In these settings, the difference in form comes from the negative examples (Eq.~\ref{eq:unitvec}).

One-hop traversal helps multi-hop questions for which the first retrieved triples are insufficient.
Without traversal, the score on MuSiQue drops (from 0.6655 to 0.6482 with BGE).
The drop is concentrated on the 189 queries for which none of the 25 retrieved triples is relevant, as judged by the LLM filter of KG-CQR.
On these queries, the gain with BGE is 0.075 without traversal and 0.112 with traversal.
On PopQA, traversal does not help, because the questions are single-hop and do not need any facts for the next hop.

\subsection{Impact of Steering Strength and Direction}
\label{sec:sensitivity}
\begin{figure*}[t]
  \centering
  \includegraphics[width=\textwidth]{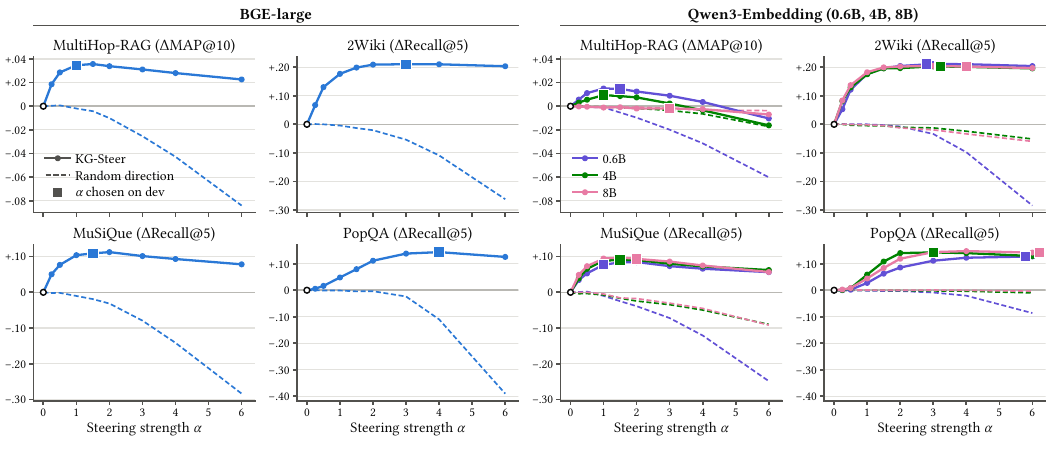}
  \Description{Eight line plots: BGE-large in the left four and Qwen3-Embedding 0.6B, 4B and 8B together in the right four, one plot per benchmark (MultiHop-RAG, 2Wiki, MuSiQue, PopQA), of the change in retrieval score from the query alone against the steering strength alpha. For 15 of the 16 retriever-benchmark pairs the KG-Steer line rises above zero for positive alpha; the exception is MultiHop-RAG with Qwen3-8B. The random-direction lines stay near zero for small alpha and fall as alpha grows.}
  \caption{Change in retrieval score from the query alone ($\Delta$) against the steering strength $\alpha$ on the test sets, at the layer chosen on the development set (left: BGE-large; right: Qwen3-Embedding). Solid lines show \method{}, and dashed lines add a random direction with the same norm. Squares mark the chosen $\alpha$ and are moved apart slightly where two retrievers chose the same value.}
  \label{fig:alpha}
\end{figure*}

Adding an arbitrary vector does not improve retrieval.
The dashed lines in Figure~\ref{fig:alpha} add a random direction with the same norm at the same layer and with the same $\alpha$.
In no setting does the random direction exceed the query alone by more than 0.0021, and the score falls sharply as $\alpha$ grows.
Vectors of the same norm lead to opposite results depending on the direction.
Retrieval improves because the added direction is built from KG knowledge.

The strength $\alpha$ sets how much knowledge is added, and too large a value lowers the score again.
In 15 of 16 settings, the score rises with $\alpha$ and declines after a peak.
On MultiHop-RAG with BGE, the score is 0.2636 at $\alpha = 1.5$ and 0.2505 at $\alpha = 6$.
In Eq.~\ref{eq:steer}, a larger $\alpha$ increases the share of the added vector relative to the original query.
Even correct knowledge moves the query away from the original intent when too much is added, which is consistent with query drift.
The knowledge direction still degrades far more slowly than the random direction.
Text concatenation has no value that controls this strength, since text is either appended or not.

In one setting, no value of $\alpha$ helps.
On MultiHop-RAG with Qwen3-8B, \method{} does not exceed the query alone at any $\alpha$.
The result in Section~\ref{sec:main-results} is therefore not caused by the choice of $\alpha$.

\subsection{Sensitivity to the Number of Retrieved Triples}
\label{sec:topk}
\begin{figure}[t]
  \centering
  \includegraphics[width=\columnwidth]{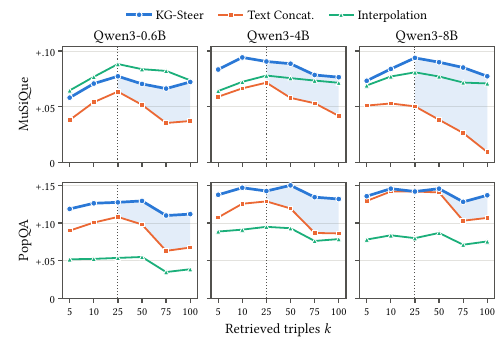}
  \Description{Six line plots, MuSiQue in the top row and PopQA in the bottom row, one column per retriever (Qwen3-Embedding 0.6B, 4B, 8B), of the change in Recall@5 from the query alone against the number of retrieved triples k (5, 10, 25, 50, 75, 100) for KG-Steer, Text Concat. and Interpolation. A dotted vertical line marks k = 25. The area between the KG-Steer line and the Text Concat. line is shaded from k = 25 to k = 100 and widens toward k = 100 in all six plots.}
  \caption{Change in Recall@5 from the query alone when Stage~1 retrieves $k$ triples, on the test sets of MuSiQue and PopQA. The dotted line marks $k = 25$, the setting of \method{}. The shaded area is the gap between \method{} and Text Concat.\ for $k \geq 25$.}
  \label{fig:topk}
\end{figure}

\method{} is less sensitive to the number of retrieved triples than text concatenation.
Stage~1 retrieves 25 triples, following KG-CQR~\cite{bui2025kgcqr}.
Figure~\ref{fig:topk} varies this number $k$ from 5 to 100 on MuSiQue and PopQA with the three Qwen3 retrievers.
At each $k$, Text Concat., Interpolation, and \method{} use the same units and the same LLM scores.
The layer, $\alpha$, and the interpolation weight stay at the values chosen with $k = 25$.

When more triples are retrieved, Text Concat.\ loses more than \method{}.
From $k = 25$ to $k = 100$, the score of Text Concat.\ falls by 0.026 to 0.043 in the six settings.
On MuSiQue with Qwen3-8B, the score falls from 0.6659 to 0.6250, close to the query alone (0.6155).
Over the same range, \method{} falls by 0.005 to 0.017.
The gap between the two therefore widens in all six settings (the shaded area in Figure~\ref{fig:topk}).
Across all six values of $k$, the score of \method{} changes by at most 0.021 in every setting, so the results do not depend on the choice of $k = 25$.

On MuSiQue, more triples give Text Concat.\ more text to append.
The appended text grows from 93 words at $k = 25$ to 156 words at $k = 100$, so the query takes a smaller share of the input.
In \method{}, the weights $\tilde{w}_u$ sum to one (Eq.~\ref{eq:compose}), so more units do not increase the strength of the added vector, which $\alpha$ sets.

\subsection{Performance across Question Types and Hops}
\label{sec:qtype}
\begin{figure}[t]
  \centering
  \includegraphics[width=\columnwidth]{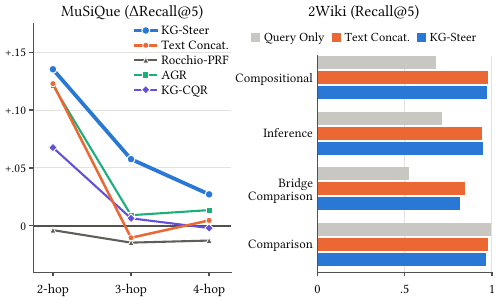}
  \Description{Two panels. Left: a line chart for MuSiQue with the number of hops (2, 3, 4) on the x axis and the change in Recall@5 from the query alone on the y axis. KG-Steer: +0.135, +0.058, +0.027. Text Concat.: +0.123, -0.010, +0.005. Rocchio-PRF: -0.004, -0.014, -0.013. AGR: +0.121, +0.009, +0.014. KG-CQR: +0.068, +0.007, -0.002. The gain of KG-Steer is significant for 4 of 4, 4 of 4, 1 of 4 retrievers. Right: a bar chart for 2Wiki with four question types. Recall@5 of the query alone, Text Concat. and KG-Steer: compositional 0.679, 0.975, 0.972; inference 0.717, 0.940, 0.946; bridge comparison 0.526, 0.847, 0.817; comparison 0.995, 0.980, 0.964.}
  \caption{Results by question type on the test sets, averaged over the four retrievers. Left: change in Recall@5 from the query alone on MuSiQue by number of hops. Each baseline group is represented by the method with the highest Recall@5 on MuSiQue. Right: Recall@5 on 2Wiki by question type.}
  \label{fig:qtype}
\end{figure}

We analyze the results on 2Wiki and MuSiQue by question type (Figure~\ref{fig:qtype}).
KG knowledge helps when the query does not mention an entity that must be found.
In three of the four question types of 2Wiki, \method{} gains much (from 0.5256 to 0.8165 for bridge comparison).
In these three types, almost no question mentions all gold passage titles of the question.

When the query already mentions every entity, added knowledge lowers the score.
In the remaining type, comparison, every question mentions all gold passage titles of the question.
The query alone finds almost all gold passages (0.9949), and \method{} scores significantly lower (0.9641).
The comparison type shows that correct but unnecessary knowledge also causes query drift.

Text concatenation works well when the appended text is short and close to the gold passages.
On 2Wiki, Text Concat.\ is on par with or better than \method{} (0.9425 vs.\ 0.9307, averaged over the four retrievers).
The appended text on 2Wiki is the shortest (a median of 48 words, against 68 to 275 words), and 92.0\% of the appended sentences come from gold passages (against 57\% to 59\%).
This difference suggests that the appended text dilutes the original query less on 2Wiki.

With more hops, the way of adding matters more.
On 2-hop questions of MuSiQue, most methods improve significantly, and the methods differ little.
On 3-hop questions, \method{} is the only one of all methods that improves significantly with all four retrievers (from 0.5478 to 0.6054).
Text Concat.\ does not exceed the query alone (0.5375) with the same knowledge.
The reason is that the appended text contains more knowledge unrelated to the gold passages as the number of hops grows.
The ratio of appended sentences from gold passages falls from 67.4\% on 2-hop questions to 55.6\% on 3-hop and 39.9\% on 4-hop questions.
\method{} is less affected because the units are weighted by score.

\subsection{Latency and Scoring LLM}
\label{sec:cost}
The cost of \method{} lies in the LLM call, and \method{} is slower than methods with one short LLM call.
\method{} calls the LLM once per query and runs the retriever several dozen times.
About 97\% of the time is spent waiting for the LLM.
For the latency measurement, the LLM omits the reason of each unit, and the units are split across parallel calls.
This setting does not significantly lower Recall@5 with BGE.
The median latency per query is 10.91 seconds on MuSiQue.
\method{} is slower than AnchorQE (2.19 seconds), SPQE (2.57 seconds), Query2doc (2.66 seconds), KG-CQR (3.41 seconds), HyDE (4.36 seconds), and QuDAR (5.03 seconds).
\method{} is faster than AGR (21.18 seconds).
The LLM reads all units and writes an answer for each unit, which explains the latency.

\begin{table}[t]
\caption{Recall@5 with BGE and median latency per query over 100 test questions, with and without triple aggregation. The percentage is the reduction in latency.}
\label{tab:aggregation}
\small
\setlength{\tabcolsep}{3.5pt}
\begin{tabularx}{\columnwidth}{l c >{\centering\arraybackslash}X c >{\centering\arraybackslash}X}
\toprule
 & \multicolumn{2}{c}{\textbf{MuSiQue}} & \multicolumn{2}{c}{\textbf{PopQA}} \\
\cmidrule(lr){2-3}\cmidrule(lr){4-5}
 & R@5 & Time (s) & R@5 & Time (s) \\
\midrule
w/o aggregation & .6547 & 16.86 & .6819 & 8.74 \\
\rowcolor{oursrow}w/ aggregation & .6655 & 10.91\rlap{\,{\footnotesize($-$35\%)}} & .6794 & 6.00\rlap{\,{\footnotesize($-$31\%)}} \\
\bottomrule
\end{tabularx}
\end{table}

Triple aggregation reduces the latency of the LLM call and keeps the score (Table~\ref{tab:aggregation}).
Without aggregation, every triple is a separate unit, and the LLM scores about 1.7 times as many units.
The LLM writes a sentence and a score for each unit, so the median latency rises from 10.91 to 16.86 seconds on MuSiQue.
Over all 16 settings, the score with aggregation does not differ significantly in 14, is higher in one, and is lower in one.
\method{} is not yet suited to applications where latency matters.

The score holds when the scoring LLM changes.
Replacing GPT-4o-mini with an open-weight LLM, the 8B model of Qwen3~\cite{yang2025qwen3}, keeps the score on MuSiQue with BGE (from 0.6655 to 0.6637).

\subsection{Case Study}
\label{sec:case}
Text concatenation more often loses gold passages that the query alone finds.
Section~\ref{sec:ablation} shows that more queries degrade with text concatenation.
We now examine what degrades at the passage level.
On MuSiQue with BGE, we count the questions where a method pushes out a gold passage that the query alone ranks in the top five.
Text Concat.\ does so on 170 questions and \method{} on 80.
Text concatenation thus loses a passage that the query alone found about twice as often.

\begin{table}[t]
\caption{Cases from MuSiQue with BGE, drawn at random from two groups. In (a) and (b), Text Concat.\ pushes out a gold passage that the query alone ranks in the top five, while \method{} keeps all such passages and finds a new one. Case (c) is the reverse. Orange marks the units appended as text, blue marks the same units used for steering, and \ldots{} marks a cut. Circled numbers are hops, and a gold rank in bold is in the top five of all 11,656 passages. R@5 is Recall@5.}
\label{tab:case}
\small
\setlength{\tabcolsep}{3pt}
\begin{tabularx}{\columnwidth}{@{}l>{\raggedright\arraybackslash}Xcc@{}}
\toprule
\textbf{Method} & \textbf{Retriever input} & \textbf{Gold rank} & \textbf{R@5} \\
\midrule
\rowcolor{qrow}\multicolumn{4}{@{}>{\raggedright\arraybackslash}p{\columnwidth}@{}}{\textbf{(a) \textcolor{casesuccess}{Success}.} What is the experimental satellite that was the forerunner to communication satellite of the operator of INSAT-4CR called?} \\
 & \settowidth{\goldind}{\textit{Gold:}~}\hangindent=\goldind \hangafter=1 \hlgold{\textit{Gold:} {\ding{172}} INSAT-4CR}\newline\hlgold{{\ding{173}} ATS-6} & \makebox[1.3em][c]{\ding{172}}\makebox[1.3em][c]{\ding{173}} & \\
\textbf{Query only} & Query & \makebox[1.3em][c]{\textbf{1}}\makebox[1.3em][c]{6} & .50 \\
\textbf{Text Concat.} & Query + \hlconcat{ATS-6, an experimental satellite} \ldots{} \hlconcat{with the Indian Space Research Organisation (ISRO)} \ldots{} & \makebox[1.3em][c]{6}\makebox[1.3em][c]{\textbf{1}} & .50 \\
\textbf{\method{}} & Query, steered with \hlsteer{ATS-6, an experimental satellite} \ldots{} \hlsteer{with the Indian Space Research Organisation (ISRO)} \ldots{} & \makebox[1.3em][c]{\textbf{2}}\makebox[1.3em][c]{\textbf{1}} & \textbf{1.00} \\
\midrule
\rowcolor{qrow}\multicolumn{4}{@{}>{\raggedright\arraybackslash}p{\columnwidth}@{}}{\textbf{(b) \textcolor{casesuccess}{Success}.} How long was the place where the Yongle Emperor greeted who the Ming court thought representatives were sent by the capitol of the city in which Guangling District is located?} \\
 & \settowidth{\goldind}{\textit{Gold:}~}\hangindent=\goldind \hangafter=1 \hlgold{\textit{Gold:} {\ding{172}\ding{173}} Sino-Tibetan relations during the Ming dynasty}\newline\hlgold{{\ding{174}} Guangling District}\newline\hlgold{{\ding{175}} Nanjing} & \makebox[1.3em][c]{\ding{172}}\makebox[1.3em][c]{\ding{173}}\makebox[1.3em][c]{\ding{174}}\makebox[1.3em][c]{\ding{175}} & \\
\textbf{Query only} & Query & \makebox[1.3em][c]{23}\makebox[1.3em][c]{\textbf{2}}\makebox[1.3em][c]{\textbf{1}}\makebox[1.3em][c]{42} & .50 \\
\textbf{Text Concat.} & Query + \hlconcat{the Yongle Emperor} \ldots{} \hlconcat{towards the Karmapa,} \ldots{} \hlconcat{greeting him personally in Nanjing.} \ldots{} & \makebox[1.3em][c]{10}\makebox[1.3em][c]{\textbf{1}}\makebox[1.3em][c]{19}\makebox[1.3em][c]{36} & .25 \\
\textbf{\method{}} & Query, steered with \hlsteer{the Yongle Emperor} \ldots{} \hlsteer{towards the Karmapa,} \ldots{} \hlsteer{greeting him personally in Nanjing.} \ldots{} & \makebox[1.3em][c]{\textbf{5}}\makebox[1.3em][c]{\textbf{1}}\makebox[1.3em][c]{\textbf{2}}\makebox[1.3em][c]{35} & \textbf{.75} \\
\midrule
\rowcolor{qrow}\multicolumn{4}{@{}>{\raggedright\arraybackslash}p{\columnwidth}@{}}{\textbf{(c) \textcolor{casefailure}{Failure}.} What is the current population in 2017 of the country being the defending champions of champions trophy?} \\
 & \settowidth{\goldind}{\textit{Gold:}~}\hangindent=\goldind \hangafter=1 \hlgold{\textit{Gold:} {\ding{172}} ICC Champions Trophy}\newline\hlgold{{\ding{173}} Demographics of Pakistan} & \makebox[1.3em][c]{\ding{172}}\makebox[1.3em][c]{\ding{173}} & \\
\textbf{Query only} & Query & \makebox[1.3em][c]{\textbf{2}}\makebox[1.3em][c]{10} & .50 \\
\textbf{Text Concat.} & Query + \hlconcat{Pakistan has a population of 207.77 million} \ldots{} \hlconcat{won their first ICC Champions Trophy} \ldots{} & \makebox[1.3em][c]{\textbf{5}}\makebox[1.3em][c]{\textbf{1}} & \textbf{1.00} \\
\textbf{\method{}} & Query, steered with \hlsteer{Pakistan has a population of 207.77 million} \ldots{} \hlsteer{won their first ICC Champions Trophy} \ldots{} & \makebox[1.3em][c]{6}\makebox[1.3em][c]{\textbf{4}} & .50 \\
\bottomrule
\end{tabularx}
\end{table}

Table~\ref{tab:case} shows three cases drawn at random.
In (a), all appended sentences are about one entity.
The passage of this entity rises to rank 1, but another gold passage that the query alone ranked first leaves the top five.
In (b), the top five of Text Concat.\ are all passages with the same title.
The passage that the query alone ranked first falls to rank 19.
In both cases, \method{} finds the new passage with the same knowledge and keeps the original passage near the top.
Case (c) is the reverse, where \method{} pushes out an original passage.

\section{Limitations and Future Work}
\label{sec:limitations}

\method{} costs more per query than methods with one short LLM call.
The LLM reads all units and writes an answer for each unit, and the retriever runs several dozen times (Section~\ref{sec:cost}).
Most of the time is spent waiting for the LLM.
This cost is paid per query, and \method{} requires no training.
The scoring step is also not tied to one LLM, since replacing GPT-4o-mini with an open-weight LLM keeps the score.

\method{} adds a vector to a hidden state of the retriever and therefore requires an open-weight retriever.
Building the steering vectors requires reading hidden states, and retrieval requires adding a vector to a hidden state (Section~\ref{sec:stage2}).
An embedding model offered only through an API returns only the final embedding and allows neither step.
QE methods that append text change only the input and still apply to such models.

This paper studies how to select and add retrieved KG knowledge.
How to build the KG and how to retrieve triples from the KG are outside the scope.
We build the KG with an existing tool and retrieve triples by similarity to the query (Sections~\ref{sec:prelim} and~\ref{sec:stage1}).
Most of the knowledge retrieved in this way is not useful (Section~\ref{sec:ablation}), and the gain shrinks on questions with more hops (Figure~\ref{fig:qtype}).
We leave methods that retrieve more useful KG knowledge to future work.

We evaluate the unit scores through retrieval results, where the scores give most of the weight to units from gold passages (Section~\ref{sec:ablation}).
A comparison of the LLM scores with human judgments of usefulness is a second direction for future work.

\section{Conclusion}
\label{sec:conclusion}

In QE, expansion knowledge is often appended to the query.
The appended text can dilute the original query and cause query drift.
We proposed \method{}, a training-free QE method that uses activation steering to add KG knowledge to the query inside the retriever.
\method{} groups retrieved triples into knowledge units and weights the steering vector of each unit by an LLM usefulness score.
On four benchmarks with four dense retrievers, \method{} achieves the best retrieval score in 12 of 16 settings and the best robustness index in 12.
The gain is large when the retriever must find a passage about an entity that the query does not mention.

Our analysis shows two points.
First, \method{} needs unit scoring and steering in combination, because most KG knowledge retrieved by similarity to the query is not useful.
Second, appending the same knowledge as text is less effective in most settings.
In existing methods, the useful part and the misleading part of the expansion enter with the same strength, so a smaller loss comes with a smaller gain.
\method{} assigns a separate strength to each unit.
These results show that how the knowledge is added matters in QE, not only what is added.

\FloatBarrier

\bibliographystyle{ACM-Reference-Format}
\bibliography{refs}

\end{document}